\documentclass[11pt,a4paper]{article}

\usepackage[T1]{fontenc}
\usepackage[utf8]{inputenc}
\usepackage{lmodern}
\usepackage[margin=2.5cm]{geometry}
\usepackage{amsmath,amssymb}
\usepackage{graphicx}
\usepackage{authblk}
\usepackage[hidelinks]{hyperref}

\newcommand{\eff}{\mathit{eff}}
\newcommand{\odd}{2\mathbb{N}+1}

\title{Ultra-stable cavity coupled with a dark matter scalar field with quadratic, quartic and sombrero potentials}

\author[1]{Yara Hariri}
\author[1]{Pierre Roset}
\author[1]{Jacques Millo}
\author[2]{David Viennot}
\author[1]{Jonathan Gillot\thanks{\texttt{jonathan.gillot@femto-st.fr}}}
\affil[1]{Universit\'e Marie et Louis Pasteur, SUPMICROTECH, CNRS, institut FEMTO-ST, Observatoire de Besan\c{c}on (OSU THETA), F-25000 Besan\c{c}on, France}
\affil[2]{Universit\'e Marie et Louis Pasteur, Institut UTINAM (CNRS UMR 6213), Observatoire de Besan\c{c}on (OSU THETA), F-25000 Besan\c{c}on, France}
\date{}

\begin{document}

\maketitle

\begin{abstract}
Astronomical observations indicate the presence of an unknown form of matter in the Universe within the framework of the $\varLambda$CDM model. Dark matter research spans a broad range of energy scales, from massive compact objects to ultra-light scalar fields, the latter forming the focus of this work. Ultra-light scalar fields are hypothesized to induce variations in the length of material objects while leaving the speed of light unaffected. Consequently, Fabry--Perot cavities provide particularly suitable instruments for detecting ultra-light dark matter, as length fluctuations of the cavity translate into measurable frequency shifts of a laser stabilized to it. Dark matter scalar fields are usually modeled with a harmonic potential, however, the only detected scalar field yet -- the Higgs field -- presents a ``sombrero'' potential which is a combination of harmonic and quartic terms. In this work, we explore the consequences of dealing with different types of potentials (quadratic, quartic and sombrero) and we emphasize that the anharmonicity of the potential increases the sensitivity of the ultra-stable cavity. We apply these findings to an ultra-stable silicon cavity in development at FEMTO-ST, designed to probe ultra-light dark matter in the $10^{-10}$~eV energy range.
\end{abstract}

\section{Introduction}

The persistent discrepancy observed in galaxy rotation curves~\cite{bosma1978,rubin1970} has led to the postulation of an additional, non-luminous matter component, known as dark matter. On cosmological scales, this component is inferred to account for approximately five times more mass than baryonic matter and is invoked to explain not only the flatness of galactic rotation curves, but also the internal dynamics of galaxy clusters~\cite{mcmillan2011} and the growth of large-scale structure~\cite{krishnan2020}. Its properties have been constrained through a broad array of observations, including X-ray studies of galaxy clusters~\cite{bradac2008}, gravitational lensing measurements~\cite{umetsu2020}, and anisotropies in the cosmic microwave background~\cite{chacko2015}.

Among the various dark matter hypotheses, considerable effort has been devoted to the direct detection of weakly interacting massive particles (WIMPs) in the mass range 10--1000~GeV, though no conclusive signal has been observed to date~\cite{safronova2018}. In parallel, increasing attention has turned toward ultralight dark matter candidates, particularly following the discovery of the Higgs boson at the Large Hadron Collider~\cite{cms2012}. The confirmation of a fundamental scalar field responsible for mass generation has strengthened the motivation to explore dark matter models based on scalar fields.

In such scenarios, dark matter is described as a coherently oscillating scalar field whose dynamics can induce temporal variations in the fundamental constants~\cite{arvanitaki2015,stadnik2015,damour2010,hees2018}. Owing to the remarkable progress in time and frequency metrology, precision instruments such as atomic clocks and ultra-stable optical cavities are increasingly employed in searches for these oscillatory signatures~\cite{arvanitaki2015,stadnik2015,derevianko2014,vantilburg2015,hees2016,wcislo2017,roberts2017,wcislo2018,roberts2021,wolf2019}. Ultra-stable Fabry-Perot resonators, which are composed of a spacer placed between two highly reflective mirrors, are especially well-suited for detecting ultralight dark matter~\cite{savalle2021}. The interaction between the oscillating scalar field and various fundamental constants causes fluctuations in the cavity length that are equivalent to the cavity optical frequency fluctuations. As a result, the oscillating scalar field can be detected by monitoring the frequency variations of a laser stabilized to the cavity.

This paper is organized in the following sections. We firstly present the theory of scalar field with three different potentials of the scalar field and we model the mechanical resonator as a mass-spring system. In a second part, these findings are applied to our cryogenic crystalline silicon cavity and the mechanical resonances are plotted for the different potentials, showing that the anharmonic component of the field add numerous mechanical resonances, increasing the sensitivity to oscillating scalar field of the Fabry-Perot cavity.

\section{Theory}

Models of scalar field dark matter~\cite{holman1983,matos2001,arvanitaki2015} have been proposed to solve the dark matter problem by introducing self-interacting ultra-light bosons similar to axion models~\cite{diluzio2020}.

\subsection{Scalar field models}

We consider a scalar field $\phi$ described by the potential $V(\phi) = \alpha\phi^2 + \beta\phi^4$, which appears as a general and more relevant potential for a scalar field~\cite{itzykson1980}. The parameters are $\alpha = m_\phi^2 c^4/\hbar^2$, with $m_\phi$ the scalar field mass if $\alpha>0$ or the imaginary mass before the spontaneous symmetry breaking if $\alpha<0$, and $4\beta$ is the coupling constant of the scalar field self-interaction. Let $\phi_0 = \max|\phi|$ be the field amplitude (supposed without dimension), we can introduce the following model parameter:
\begin{equation}
  m = \frac{\beta\phi_0^2}{\alpha + 2\beta\phi_0^2}.
  \label{eq:m}
\end{equation}
This model includes several physical situations:
\begin{itemize}
  \item Case $m=0$ ($\alpha>0$ and $\beta=0$): harmonic potential, which is the case treated in the state-of-the art ultra-stable cavity experiment~\cite{savalle2021}.
  \item Case $m=\frac12$ ($\alpha=0$ and $\beta>0$): pure $\phi^4$-potential of self-interaction.
  \item Case $0<m<\frac12$ ($\alpha>0$ and $\beta>0$): self-interaction added to an harmonic potential.
  \item Case $\frac12<m<1$ ($\alpha<0$ and $\beta>0$): Mexican hat potential associated with a spontaneous symmetry breaking phenomenon.
\end{itemize}

By assuming an uniform scalar field in the neighbourhood of the experiment and by neglecting the effect of the cosmic expansion, the Klein-Gordon equation describing the scalar field becomes:
\begin{gather}
  \ddot\phi + \frac12\frac{\partial V}{\partial\phi} = 0, \label{eq:KG}\\
  \ddot\phi + \alpha\phi + 2\beta\phi^3 = 0. \label{eq:KG2}
\end{gather}
We can see the self-interaction as an effective $\phi$-dependent mass: $m_\phi^{\eff}(\phi) = \frac{\hbar}{c^2}\sqrt{\alpha+2\beta\phi^2}$. We set
\begin{equation}
  m_\phi^{\eff} \equiv m_\phi^{\eff}(\phi_0) = \frac{\hbar}{c^2}\sqrt{\alpha+2\beta\phi_0^2}
  \label{eq:meff}
\end{equation}
the maximal effective mass.

The first integral of eq.~\eqref{eq:KG} is
\begin{equation}
  \mathcal{H} = \frac{\dot\phi^2}{2} + \frac{V(\phi)}{2},
  \label{eq:H}
\end{equation}
considering that
\begin{equation}
  \dot{\mathcal{H}} = \ddot\phi\dot\phi + \frac12\frac{\partial V}{\partial\phi}\dot\phi = 0.
\end{equation}
$\mathcal{H}$ being the scalar quantity conserved during the evolution, it is proportional to the field energy density: $\mathcal{H} = \kappa\,\rho_{\mathrm{DM}}c^4$ where $\rho_{\mathrm{DM}}$ is dark matter mass density. $\rho_{\mathrm{DM}}$ is constrained by astronomical observation and is estimated between $0.4~\mathrm{GeV/cm^3}$~\cite{salucci2010} and $0.1~\mathrm{GeV/cm^3}$~\cite{sofue2025} at the orbit of the Sun in the Galaxy. The proportionality constant is $\kappa = 8\pi G/c^4$, accordingly with General Relativity (GR).

\subsection{Field oscillations}

By using $x = \sqrt{\alpha+2\beta\phi_0^2}\,t$ and the variable change $y=\phi/\phi_0$, eq.~\eqref{eq:KG2} becomes
\begin{equation}
  y'' + (1-2m)y + 2my^3 = 0.
\end{equation}
This equation defines the Jacobi elliptic cosine function $y(x) = \mathrm{cn}(x;m)$ of eccentricity parameter $m$~\cite{abramowitz1964}, which is a $(4K_m)$-periodic function where $K_m = \int_0^1 \frac{dt}{\sqrt{(1-t^2)(1-mt^2)}}$ is the Jacobi elliptic integral of the first kind. We have then
\begin{equation}
  \phi(t) = \phi_0\,\mathrm{cn}\left(\sqrt{\alpha+2\beta\phi_0^2}\,t;m\right).
  \label{eq:phit}
\end{equation}
In the case $m=0$, $\phi(t) = \phi_0\cos(\sqrt{\alpha}t)$ is just a circular cosine. The oscillation pulsation $\omega_\phi$ of the scalar field is then proportional to its maximal effective mass:
\begin{equation}
  \omega_\phi = \frac{\pi}{2K_m}\sqrt{\alpha+2\beta\phi_0^2} = \frac{\pi c^2}{2K_m\hbar}m_\phi^{\eff}
\end{equation}
$\phi(t)$ can be decomposed in Fourier series as follows (see~\cite{abramowitz1964}):
\begin{equation}
  \phi(t) = \phi_0\sum_{p\in\odd} a_p\cos(p\omega_\phi t)
  \label{eq:fourier}
\end{equation}
with $a_{2p+1} = \frac{2\pi}{\sqrt{m}K_m}\frac{q^{p+1/2}}{1+q^{2p+1}}$ where $q = e^{-\pi\frac{K_{1-m}}{K_m}}$.

\subsection{Field amplitude}

From eq.~\eqref{eq:phit} we have $\dot\phi = -\varpi\phi_0\,\mathrm{dn}(\varpi t;m)\,\mathrm{sn}(\varpi t;m)$ (with $\varpi = \sqrt{\alpha+2\beta\phi_0^2}$) where sn and dn denote the Jacobi elliptic sine and the Jacobi delta amplitude function. It follows that the first integral of~\eqref{eq:KG} is
\begin{equation}
  \mathcal{H} = (\alpha+2\beta\phi_0^2)\frac{\phi_0^2}{2}\mathrm{dn}^2\mathrm{sn}^2 + \frac{\alpha}{2}\phi_0^2\mathrm{cn}^2 + \frac{\beta}{2}\phi_0^4\mathrm{cn}^4.
\end{equation}
By using the classical relations $\mathrm{dn}^2 = m\,\mathrm{cn}^2 + 1 - m$ and $\mathrm{cn}^2+\mathrm{sn}^2 = 1$, we have
\begin{align*}
  \mathcal{H} &= \frac{\alpha}{2}\phi_0^2(\mathrm{sn}^2+\mathrm{cn}^2) + \frac{\beta}{2}\phi_0^4\left(\mathrm{cn}^2(\mathrm{sn}^2+\mathrm{cn}^2)+\mathrm{sn}^2\right),\\
  \mathcal{H} &= \frac{\alpha}{2}\phi_0^2 + \frac{\beta}{2}\phi_0^4.
\end{align*}
We conclude that the scalar field amplitude $\phi_0$ is related to the dark matter density as:
\begin{equation}
  \phi_0 = \begin{cases}
    \sqrt{\dfrac{2\kappa\rho_{\mathrm{DM}}c^4}{\alpha}} & \text{if } \beta = 0\\[2ex]
    \sqrt{-\dfrac{\alpha}{2\beta} + \dfrac{1}{2\beta}\sqrt{\alpha^2 + 8\beta\kappa\rho_{\mathrm{DM}}c^4}} & \text{if } \beta\neq 0
  \end{cases}
\end{equation}

\section{Application to an ultra-stable cryogenic single crystal silicon cavity}

\subsection{Ultra-stable cavity coupled with a dark matter scalar field}

The core of the experiment in development is a single-crystal silicon optical cavity consisting of a horizontally oriented tapered spacer of length $l_0 = 0.14$~m and two optically contacted mirrors. These mirrors are fabricated from single-crystal silicon substrates coated with amorphous dielectric multi layers, offering a measured finesse of 355000. A laser beam is injected inside the cavity and transmitted only if the laser frequency is resonant with $\nu(t) = N\,c\,/\,2\,l(t)$, with $N$ the number of free spectral ranges (FSR) equal to $c/2l(t)$. The laser is then frequency locked to this ultra-stable cavity with the Pound-Drever-Hall technique (PDH)~\cite{black2001} ensuring that the laser frequency follows the length fluctuations of the cavity, within a bandwidth of the control loop and with the condition of a large gain. Consequently, the frequency fluctuations of the laser $\delta\nu(t)$ are directly proportional to the length fluctuations of the cavity $\delta l(t)$, whether they are due to a scalar field or another effect:
\begin{equation}
  \frac{\delta\nu(t)}{\nu_0} = -\frac{\delta l(t)}{l_0}.
  \label{eq:dnu}
\end{equation}

At an operating temperature of 17~K, the thermal Brownian noise-limited fractional frequency instability is estimated to be on the order of $3\times10^{-17}$, equivalent to length fluctuations of $4\times10^{-18}$~m according to equation~\eqref{eq:dnu}, which is approximately 200 times smaller than the proton charge radius. This targeted best possible performance is however reached after mitigating several stray effects affecting both the cavity length or the laser frequency.

The scalar field signal encoded in the laser frequency can be extracted by comparing the laser with itself through an unequal delay interferometer in a double Mach-Zehnder configuration~\cite{savalle2021} or by implementing the frequency measurement of the beatnote signal with another optical frequency reference~\cite{kennedy2020}. Moreover, the PDH servo loop bandwidth limits the efficiency of the detection, and we estimate that the laser frequency can follow the length fluctuation up to 300~kHz. The bandwidth can however be increased up to several MHz with a different frequency correction scheme using an electro-optic modulator~\cite{kohlhaas2012}.

In addition, the high mechanical quality factor of silicon enables a significant improvement in sensitivity. In the experiment carried out at the Observatoire de Paris~\cite{savalle2021}, the quality factor of ULE glass was measured to be $Q_{ULE} = 6.1\times10^4$~\cite{millo2009}. In contrast, mono-crystalline silicon reaches a quality factor of $Q_{Si} = 5\times10^7$, which is nearly three orders of magnitude higher. This allows resonance peaks higher than for ULE spacer cavities and thus improves the sensitivity of the instrument for dark matter detection purpose.

\subsection{Modeling of a resonator with a mass-spring}

\begin{figure}[!tbp]
  \centering
  \includegraphics[width=0.6\textwidth]{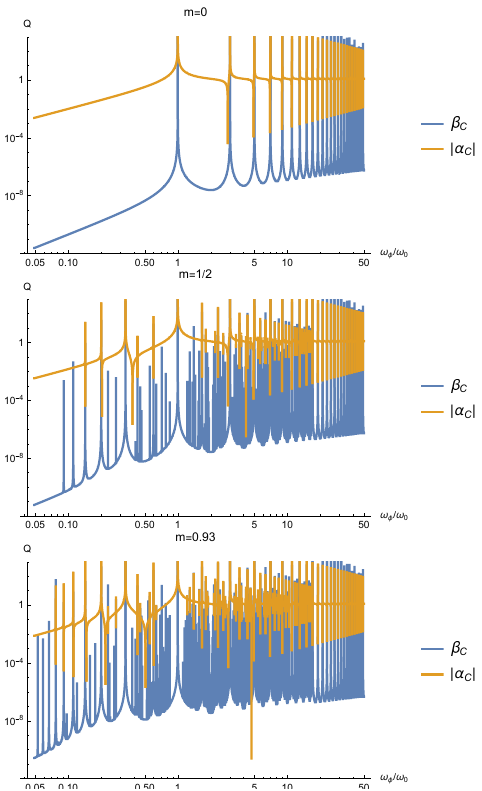}
  \caption{The reduced amplitudes $\alpha_C$ and $\beta_C$ for the harmonic potential (up), the pure $\phi^4$ potential (middle) and the Mexican hat potential (down), for $Q_0 = 5\times10^7$. The computations have been realised with a truncation of the sums onto $n,p\in\odd$ fixed to 51. The plot is represented on a double logarithmic scale. This graph shows the general shape of the curves, but the heights of the resonance peaks are not perfectly calculated by the numerical method used. See fig.~\ref{fig:2} for a correct estimate of the peak heights.}
  \label{fig:1}
\end{figure}

As in~\cite{savalle2021}, the cavity is modeled by a chain of coupled harmonic oscillators. The scalar field can be directly coupled with the electrons of the cavity atoms, giving them an effective mass that oscillates with it; or/and it can be coupled with the electromagnetic field implying an effective fine-structure constant that oscillates with it. In all cases, this results in an exciting force on the atoms of the cavity which follows the oscillations of the scalar field. We denote by $\varDelta$ the resulting coupling constant of the interaction of the scalar field with the cavity atoms. Let $\omega_0$ be the cavity main resonance pulsation ($\omega_0\simeq 2\pi\times 32$~kHz with our silicon cavity~\cite{hariri2024}), $Q_0$ be the mechanical cavity quality factor and $D_n(t)$ be the atom displacement in the cavity mode $n$. The equation of motion is:
\begin{equation}
  \ddot D_n + \frac{\omega_n}{Q_n}\dot D_n + \omega_n^2 D_n = b_n l_0\varDelta\phi_0\sum_{p\in\odd} a_p\omega_{\phi,p}^2\cos(\omega_{\phi,p}t)
\end{equation}
where $\omega_n = n\omega_0$, $Q_n = Q_0/n$, $b_n = \sqrt{8l_0}/\pi^2n^2$ and $\omega_{\phi,p} = p\omega_\phi$. By linearity, we can write $D_n = \sum_{p\in\odd} D_{np}$ with
\begin{equation}
  \ddot D_{np} + \frac{\omega_n}{Q_n}\dot D_{np} + \omega_n^2 D_{np} = b_n l_0\varDelta\phi_0 a_p\omega_{\phi,p}^2\cos(\omega_{\phi,p}t).
\end{equation}
The solution of this last equation in the steady state is for $n\in\odd$ (only the odd modes are excited by the symmetric force induced by the scalar field):
\begin{equation}
  D_{np}(t) = b_n l_0\varDelta\phi_0 a_p\left(C_{np}\cos(\omega_{\phi,p}t) + S_{np}\sin(\omega_{\phi,p}t)\right)
\end{equation}
with
\begin{align}
  C_{np} &= \frac{Q_n^2\omega_{\phi,p}^2(\omega_n^2-\omega_{\phi,p}^2)}{Q_n^2(\omega_n^2-\omega_{\phi,p}^2)^2 + \omega_n^2\omega_{\phi,p}^2},\\
  S_{np} &= \frac{Q_n\omega_n\omega_{\phi,p}^3}{Q_n^2(\omega_n^2-\omega_{\phi,p}^2)^2 + \omega_n^2\omega_{\phi,p}^2}.
\end{align}
It follows that the cavity length oscillates as
\begin{equation}
  l(t) = l_0 - l_0\varDelta\phi_0\left(\sum_{p\in\odd} a_p\left(1+\frac{8}{\pi^2}\alpha_{Cp}\right)\cos(\omega_{\phi,p}t) + \sum_{p\in\odd}\frac{8}{\pi^2}a_p\beta_{Cp}\sin(\omega_{\phi,p}t)\right)
\end{equation}
with $\alpha_{Cp} = \sum_{n\in\odd}\frac{C_{np}}{n^2}$ and $\beta_{Cp} = \sum_{n\in\odd}\frac{S_{np}}{n^2}$. Let $\alpha_C = \sum_{p\in\odd}a_p\alpha_{Cp}$ and $\beta_C = \sum_{p\in\odd}a_p\beta_{Cp}$ be the reduced amplitudes, their shape is shown fig.~\ref{fig:1}.

\begin{figure}[!tbp]
  \centering
  \includegraphics[width=0.7\textwidth]{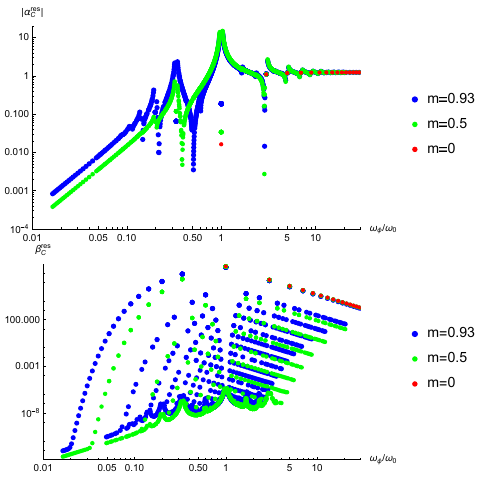}
  \caption{The reduced amplitudes $\alpha_C$ and $\beta_C$ at the resonances for the harmonic potential in red ($m=0$), the pure $\phi^4$ potential in green ($m=0.5$) and the Mexican hat in blue ($m=0.93$), for $Q_0 = 5\times10^7$. The computations have been realised with a truncation of the sums onto $n,p\in\odd$ fixed to 61. The plot is represented on a double logarithmic scale.}
  \label{fig:2}
\end{figure}

\begin{figure}[!tbp]
  \centering
  \includegraphics[width=0.7\textwidth]{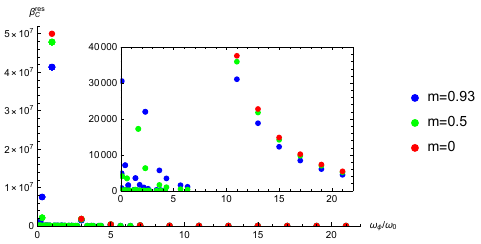}
  \caption{Reduced resonance amplitudes $\beta_C^{res}$ for the harmonic potential (red), the pure $\phi^4$ potential (green) and the Mexican hat potential (blue), for $Q_0 = 5\times10^7$. The computations have been realised with a truncation of the sums onto $n,p\in\odd$ fixed to 61.}
  \label{fig:3}
\end{figure}

\begin{figure}[!tbp]
  \centering
  \includegraphics[width=0.7\textwidth]{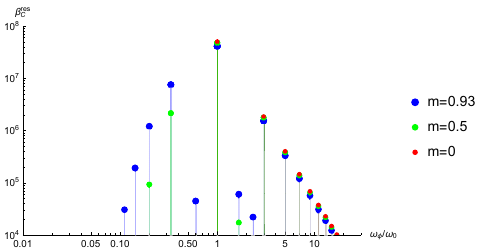}
  \caption{Same as fig.~\ref{fig:2} but restricted to higher resonances for the harmonic potential in red ($m=0$), the pure $\phi^4$ potential in green ($m=0.5$) and the Mexican hat potential in blue ($m=0.93$), for $Q_0 = 5\times10^7$. The plot is represented on a double logarithmic scale.}
  \label{fig:4}
\end{figure}

Resonances occur when $\omega_\phi = ((2n+1)/(2p+1))\omega_0$. With an anharmonic potential, we have then resonances at subharmonic frequencies $\frac{\omega_0}{2p+1}$ which do not exist in the harmonic potential case. The resonance amplitudes are drawn in fig.~\ref{fig:2}. We can note that for the resonances which are common to the harmonic and anharmonic cases, the resonance amplitudes are lesser in anharmonic cases, as we can see in fig.~\ref{fig:3}. We can focus only onto the higher resonances (which have the best chance of emerging from the noise); these ones are represented fig.~\ref{fig:4}.

\section{Discussion}

The anharmonicity of the potential increases the sensitivity of the spacer of the cavity to scalar field, because of supplemental resonances. Inasmuch as the bandwidth of the PDH servo loop constrains the sensitivity of the experiment on $\omega_\phi$ below 300~kHz, the existence of additional resonances in the detection bandwidth at low frequency due to anharmonicity is consequently an interesting development. In addition, the scalar field amplitude $\phi_0$ depends not only on the local dark matter density $\rho_{\mathrm{DM}}$ but also on $\alpha$ and $\beta$, and is enhanced compared to the purely harmonic case. In light of this result, the current constraint on the coupling parameter $\varDelta$ could possibly be re-evaluated with a sombrero potential.

For the sake of simplicity, we approximate the scalar field as a single coherent field. However, according to current astrophysical understanding, dark matter is stable and self-gravitating. Owing to the velocity distribution within the galactic halo, the scalar field should more accurately be described as a superposition of stochastic scalar field components, leading to a characteristic signature that could validate its detection~\cite{savalle2021}.

\section{Conclusion}

We presented an extension of the interaction between fundamental constants and a dark matter scalar field by using a more realistic potential. Actually, while the dark matter scalar fields are often approximated by a quadratic harmonic potential, we emphasize that the only experimentally discovered scalar field up to now is the Higgs field, which has a famous sombrero shape. In view of this, it appears useful to reconsider interaction of scalar fields with fundamental constants with quartic anharmonicity. One logical application is the ultra-stable cavities used to develop dark matter detection test, in which the cavity spacer itself acts as mechanical oscillator sensitive to scalar field. However, one can expect that an anharmonic potential has consequences in dark matter detection tests done with atomic clocks too. Up to now, none of these tests led to detection of dark matter, but it instead imposed constraints on the coupling parameters between scalar fields and fundamental constants. These constraints could be refined considering the naturalness of the Mexican hat potential in comparison to the simple harmonic potential.


\begin{thebibliography}{99}

\bibitem{bosma1978}
A.~Bosma.
\newblock {\em The distribution and kinematics of neutral hydrogen in spiral galaxies of various morphological types}.
\newblock PhD thesis, March 1978.

\bibitem{rubin1970}
Vera~C. Rubin and W.~Kent Ford, Jr.
\newblock Rotation of the Andromeda Nebula from a Spectroscopic Survey of Emission Regions.
\newblock {\em ApJ}, 159:379, February 1970.

\bibitem{mcmillan2011}
Paul~J. McMillan.
\newblock Mass Models of the Milky Way.
\newblock {\em Monthly Notices of the Royal Astronomical Society}, 414(3):2446--2457, July 2011.

\bibitem{krishnan2020}
Charutha Krishnan, Omar Almaini, Nina~A Hatch, Aaron Wilkinson, David~T Maltby, Christopher~J Conselice, Dale Kocevski, Hyewon Suh, and Vivienne Wild.
\newblock The clustering of X-ray AGN at $0.5 < z < 4.5$: host galaxies dictate dark matter halo mass.
\newblock {\em Monthly Notices of the Royal Astronomical Society}, 494(2):1693--1704, May 2020.

\bibitem{bradac2008}
Maru\v{s}a Brada\v{c}, Tim Schrabback, Thomas Erben, Michael McCourt, Evan Million, Adam Mantz, Steve Allen, Roger Blandford, Aleksi Halkola, Hendrik Hildebrandt, Marco Lombardi, Phil Marshall, Peter Schneider, Tommaso Treu, and Jean-Paul Kneib.
\newblock Dark Matter and Baryons in the X-Ray Luminous Merging Galaxy Cluster RX J1347.5--1145.
\newblock {\em ApJ}, 681(1):187, July 2008.

\bibitem{umetsu2020}
Keiichi Umetsu.
\newblock Cluster--galaxy weak lensing.
\newblock {\em Astron Astrophys Rev}, 28(1):7, November 2020.

\bibitem{chacko2015}
Zackaria Chacko, Yanou Cui, Sungwoo Hong, and Takemichi Okui.
\newblock Hidden dark matter sector, dark radiation, and the CMB.
\newblock {\em Phys. Rev. D}, 92(5):055033, September 2015.

\bibitem{safronova2018}
M.~S. Safronova, D.~Budker, D.~DeMille, Derek~F. Jackson Kimball, A.~Derevianko, and Charles~W. Clark.
\newblock Search for New Physics with Atoms and Molecules.
\newblock {\em Rev. Mod. Phys.}, 90(2):025008, June 2018.

\bibitem{cms2012}
CMS Collaboration.
\newblock Observation of a new boson at a mass of 125 GeV with the CMS experiment at the LHC.
\newblock {\em Phys. Lett. B}, 716(1):30--61, September 2012.

\bibitem{arvanitaki2015}
Asimina Arvanitaki, Junwu Huang, and Ken Van~Tilburg.
\newblock Searching for dilaton dark matter with atomic clocks.
\newblock {\em Phys. Rev. D}, 91(1):015015, January 2015.

\bibitem{stadnik2015}
Y.~V. Stadnik and V.~V. Flambaum.
\newblock Can Dark Matter Induce Cosmological Evolution of the Fundamental Constants of Nature?
\newblock {\em Phys. Rev. Lett.}, 115(20):201301, November 2015.

\bibitem{damour2010}
Thibault Damour and John~F. Donoghue.
\newblock Equivalence principle violations and couplings of a light dilaton.
\newblock {\em Phys. Rev. D}, 82(8):084033, October 2010.

\bibitem{hees2018}
Aur\'elien Hees, Olivier Minazzoli, Etienne Savalle, Yevgeny~V. Stadnik, and Peter Wolf.
\newblock Violation of the equivalence principle from light scalar dark matter.
\newblock {\em Phys. Rev. D}, 98(6):064051, September 2018.

\bibitem{derevianko2014}
A.~Derevianko and M.~Pospelov.
\newblock Hunting for topological dark matter with atomic clocks.
\newblock {\em Nature Phys.}, 10(12):933--936, December 2014.

\bibitem{vantilburg2015}
Ken Van~Tilburg, Nathan Leefer, Lykourgos Bougas, and Dmitry Budker.
\newblock Search for Ultralight Scalar Dark Matter with Atomic Spectroscopy.
\newblock {\em Phys. Rev. Lett.}, 115(1):011802, June 2015.

\bibitem{hees2016}
A.~Hees, J.~Gu\'ena, M.~Abgrall, S.~Bize, and P.~Wolf.
\newblock Searching for an Oscillating Massive Scalar Field as a Dark Matter Candidate Using Atomic Hyperfine Frequency Comparisons.
\newblock {\em Phys. Rev. Lett.}, 117(6):061301, August 2016.

\bibitem{wcislo2017}
P.~Wcis{\l}o, P.~Morzy\'nski, M.~Bober, A.~Cygan, D.~Lisak, R.~Ciury{\l}o, and M.~Zawada.
\newblock Experimental constraint on dark matter detection with optical atomic clocks.
\newblock {\em Nat. Astron.}, 1(1):0009, January 2017.

\bibitem{roberts2017}
Benjamin~M. Roberts, Geoffrey Blewitt, Conner Dailey, Mac Murphy, Maxim Pospelov, Alex Rollings, Jeff Sherman, Wyatt Williams, and Andrei Derevianko.
\newblock Search for domain wall dark matter with atomic clocks on board global positioning system satellites.
\newblock {\em Nat. Commun.}, 8(1):1195, December 2017.

\bibitem{wcislo2018}
P.~Wcis{\l}o, P.~Ablewski, K.~Beloy, S.~Bilicki, M.~Bober, R.~Brown, R.~Fasano, R.~Ciury{\l}o, H.~Hachisu, T.~Ido, J.~Lodewyck, A.~Ludlow, W.~McGrew, P.~Morzy\'nski, D.~Nicolodi, M.~Schioppo, M.~Sekido, R.~Le~Targat, P.~Wolf, X.~Zhang, B.~Zjawin, and M.~Zawada.
\newblock New bounds on dark matter coupling from a global network of optical atomic clocks.
\newblock {\em Sci. Adv.}, 4(12):4869, December 2018.

\bibitem{roberts2021}
B.~M. Roberts and A.~Derevianko.
\newblock Precision measurement noise asymmetry and its annual modulation as a dark matter signature.
\newblock {\em Universe}, 7(3):50, February 2021.

\bibitem{wolf2019}
Peter Wolf, Rodrigo Alonso, and Diego Blas.
\newblock Scattering of light dark matter in atomic clocks.
\newblock {\em Phys. Rev. D}, 99(9):095019, May 2019.

\bibitem{savalle2021}
Etienne Savalle, Aurelien Hees, Florian Frank, Etienne Cantin, Paul-Eric Pottie, Benjamin~M. Roberts, Lucie Cros, Ben~T. McAllister, and Peter Wolf.
\newblock Searching for dark matter with an unequal delay interferometer.
\newblock {\em Phys. Rev. Lett.}, 126(5):051301, February 2021.

\bibitem{holman1983}
R.~Holman, G.~Lazarides, and Q.~Shafi.
\newblock Axions and the dark matter of the universe.
\newblock {\em Phys. Rev. D}, 27:995--997, Feb 1983.

\bibitem{matos2001}
Tonatiuh Matos and L.~Arturo Ure\~na-L\'opez.
\newblock Further analysis of a cosmological model with quintessence and scalar dark matter.
\newblock {\em Phys. Rev. D}, 63(6):063506, February 2001.

\bibitem{diluzio2020}
L.~Di~Luzio, M.~Giannotti, E.~Nardi, and L.~Visinelli.
\newblock The landscape of QCD axion models.
\newblock {\em Physics Reports}, 870:1--117, 2020.

\bibitem{itzykson1980}
Claude Itzykson and Jean-Bernard Zuber.
\newblock {\em Quantum Field Theory}.
\newblock Dover Publications, New York, 1980.

\bibitem{salucci2010}
P.~Salucci, F.~Nesti, G.~Gentile, and C.~Frigerio Martins.
\newblock The dark matter density at the Sun's location.
\newblock {\em A\&A}, 523:A83, November 2010.

\bibitem{sofue2025}
Yoshiaki Sofue and Mikito Kohno.
\newblock The inner rotation curve of the Milky Way.
\newblock {\em Publ Astron Soc Jpn Nihon Tenmon Gakkai}, 77(6):1335--1349, December 2025.

\bibitem{abramowitz1964}
Milton Abramowitz and Irene Stegun.
\newblock {\em Handbook of Mathematical Functions}.
\newblock Dover Publications, New York, 1964.

\bibitem{black2001}
Eric~D. Black.
\newblock An introduction to Pound--Drever--Hall laser frequency stabilization.
\newblock {\em Am. Jour. of Phys.}, 69(1):79--87, January 2001.

\bibitem{kennedy2020}
Colin~J. Kennedy, Eric Oelker, John~M. Robinson, Tobias Bothwell, Dhruv Kedar, William~R. Milner, G.~Edward Marti, Andrei Derevianko, and Jun Ye.
\newblock Precision Metrology Meets Cosmology: Improved Constraints on Ultralight Dark Matter from Atom-Cavity Frequency Comparisons.
\newblock {\em Phys. Rev. Lett.}, 125(20):201302, November 2020.

\bibitem{kohlhaas2012}
Ralf Kohlhaas, Thomas Vanderbruggen, Simon Bernon, Andrea Bertoldi, Arnaud Landragin, and Philippe Bouyer.
\newblock Robust laser frequency stabilization by serrodyne modulation.
\newblock {\em Opt. Lett.}, 37(6):1005--1007, March 2012.

\bibitem{millo2009}
J.~Millo, D.~V. Magalh\~aes, C.~Mandache, Y.~Le~Coq, E.~M.~L. English, P.~G. Westergaard, J.~Lodewyck, S.~Bize, P.~Lemonde, and G.~Santarelli.
\newblock Ultrastable lasers based on vibration insensitive cavities.
\newblock {\em Phys. Rev. A}, 79(5):053829, May 2009.

\bibitem{hariri2024}
Yara Hariri, Jacques Millo, Cl\'ement Lacro\^ute, Joann\`es Barbarat, Yann Kersal\'e, and Jonathan Gillot.
\newblock Development of a laser stabilized on an ultra-stable silicon cryogenic Fabry-Perot cavity for dark matter detection.
\newblock {\em Journal of Physics: Conference Series}, 2889(1):012059, November 2024.

\end{thebibliography}
\end{document}